\documentclass[
    aip,
    jcp,
    amsmath,
    amssymb,
    reprint,
    longbibliography
]{revtex4-1}

\usepackage[colorlinks,linkcolor=blue,urlcolor=blue,citecolor=blue]{hyperref}
\usepackage{graphicx}

\begin{document}

\title{Machine learned semilocal model for exact exchange: Energies and optimized effective potentials}

\author{Qihao Cheng}
\affiliation{College of Computing, Georgia Institute of Technology, Atlanta, GA 30332, USA}
\author{Victor Fung}
\affiliation{College of Computing, Georgia Institute of Technology, Atlanta, GA 30332, USA}
\author{Andrew J. Medford}
\affiliation{College of Engineering, Georgia Institute of Technology, Atlanta, GA 30332, USA}
\author{Phanish Suryanarayana}
\email{phanish.suryanarayana@ce.gatech.edu}
\affiliation{College of Computing, Georgia Institute of Technology, Atlanta, GA 30332, USA}
\affiliation{College of Engineering, Georgia Institute of Technology, Atlanta, GA 30332, USA}


\begin{abstract}
We present a machine learned semilocal model for exact exchange within
the optimized effective potential (OEP) framework. In particular, we
model the exact exchange energy at the level of the meta-generalized
gradient approximation, and determine its parameters using a loss
function that includes both the energy and the OEP exchange potential,
with the contribution from the latter defined in terms of the density
response. Considering the PBE0 hybrid functional as a representative
example, we train the model on all-electron calculations for spherical
atoms, wherein the OEP exchange potentials are verified against an
asymptotic analysis that accounts for nearly degenerate outermost
subshells. We find in self-consistent calculations that the model
generally provides an improvement over the underlying generalized
gradient approximation, not only for atoms, but also for molecules and
solids in pseudopotential calculations, without any retraining.
Moreover, we find that the remaining error in the energies is
predominantly functional-driven, rather than density-driven.
Overall, this work represents a step toward an accurate and efficient
alternative to exact exchange within the OEP framework for electronic
structure calculations.
\end{abstract}

\maketitle


\section{Introduction}
\label{sec:introduction}

Over the past few decades, Kohn--Sham density functional theory
(DFT)\cite{hohenbergkohnpaper,Kohn-shampaper} has become a cornerstone
of materials and chemical sciences research, owing to the fundamental
physical insight it can provide and its strong predictive power. In
particular, its favorable accuracy-to-computational-cost ratio relative
to other ab initio methods has made it the method of choice for a wide
range of applications, including the generation of the large-scale
databases that underpin data-driven
discovery.\cite{ramakrishnan2014qm9,jain2013materials,chanussot2021oc20}
Notably, the accuracy and computational cost of Kohn--Sham DFT
calculations are primarily dictated by the choice of the
exchange-correlation functional, which encodes the many-body electron
interactions and constitutes the principal approximation within the
formalism.

A hierarchy of approximations has been developed for the
exchange-correlation functional, wherein higher accuracy generally comes
at the expense of increased computational cost. Semilocal functionals,
which include the generalized gradient approximation
(GGA)\cite{Langreth-Mehl-OEP-plane-wave,Becke88,PBE} and the
meta-generalized gradient approximation
(meta-GGA),\cite{TPSS,M06L,SCAN,r2SCAN,SCANL} are the most widely used
in practice, given the accuracy they provide at relatively low
computational cost. Hybrid functionals, which incorporate a fraction of
the exact exchange,\cite{Becke1993DensityfunctionalTI,perdew1996mixing,adamo1999toward}
overcome a number of the limitations of semilocal functionals, thereby
providing higher accuracy for a range of
properties.\cite{gill1992investigation,becke1993new,becke1996density,adamo1999accurate,garza2016predicting}
However, the exact exchange is orbital-dependent, giving rise to a
nonlocal operator within the generalized Kohn--Sham formalism, whose
application increases the computational cost by an order of magnitude or
more relative to semilocal functionals.\cite{lin2016ace,jing2024efficient} This represents
the bottleneck in hybrid functionals, limiting the system sizes and time
scales that can be accessed. Notably, the exact exchange also appears in
functionals based on many-body perturbation theory, e.g., the random
phase approximation (RPA),\cite{ren2012random,eshuis2012electron} where
it can become the bottleneck when the correlation is replaced by a
machine learned model.\cite{MLRPAKresse}

The exact exchange can alternatively be incorporated within the
Kohn--Sham formalism through the optimized effective potential (OEP)
method,\cite{OEP-Sharp-Horton,oepjdtalman} wherein the nonlocal operator
is replaced by a local, multiplicative exchange potential, determined
such that the resulting orbitals minimize the total energy. In
particular, this potential is such that the density remains unchanged to
first order when it is replaced by the nonlocal
operator,\cite{OEP-exchange-4-kummel-atoms-molecules,OEP-exchange-5-kummel-atoms-molecules}
whereby the energies and densities are generally found to be close to
those obtained with the nonlocal operator. This, along with the local
nature of the potential, makes the method an attractive alternative, as
evidenced by its application to a range of
systems.\cite{OEP-exchange-15-engel-atoms-molecules,OEP-exchange-2-ivanov-atoms-molecules,OEP-EXCHANGE-1-gorling-atoms-molecules,OEP-exchange-10-solids-gorling,OEP-exchange-11-solids-gorling}
However, the determination of the OEP exchange potential requires the response of the
density to changes in the potential, and is numerically challenging in
regions of low density, which makes the method even more expensive and
complex than its generalized Kohn--Sham counterpart. Consequently, the
cost associated with the exact exchange remains substantially higher
than that of semilocal functionals, irrespective of the formalism
adopted.

Machine learning provides a natural avenue for overcoming this trade-off
between accuracy and computational
cost.\cite{snyder2012finding,pederson2022machine} Indeed, a number of
machine learned models have been developed for the exchange-correlation
functional.\cite{lei2019design,Nagai2019CompletingDF,dick2020machine,nagai2022machine,zhuang2025potentials,li2021regularizer,kasim2021learning,chen2021deepks,kirkpatrick2021pushing,luise2025accurate,schmidt2019nonlocal,MLvikram,paul2026nnlap}
However, the associated reference data generally requires correlated
wavefunction methods, which makes it expensive to generate and largely
restricted to small molecules. Alternatively, the exact exchange can be
modeled by itself, whereby the reference energies and the corresponding
OEP exchange potentials can be generated more readily, and the
correlation can be treated separately, as in hybrid functionals and the
RPA. A semilocal model is particularly attractive in this context, since
it can be employed in any DFT code at the cost of semilocal functionals,
while targeting the accuracy of its nonlocal counterpart. In fact, exact
exchange has long been employed in the construction of semilocal
approximations.\cite{Becke88,OEP-exchange-16-engel-atoms-molecules,becke1989exchange,becke2006simple}
More recently, machine learned models have been developed for the exact
exchange energy, though based on nonlocal and orbital-dependent
descriptors.\cite{bystrom2022cider,bystrom2024nonlocal} Nevertheless,
machine learned semilocal models for exact exchange that are trained on
the OEP exchange potential and are applicable to self-consistent
calculations of atoms, molecules, and solids alike have remained
relatively unexplored.

Atomic structure calculations,\cite{herman1963atomic,dftatom,lehtolafem2,CERTIK2024109051,cheng2026atomsfe} which exploit the spherical symmetry of isolated atoms to solve the
electronic structure problem in radial coordinates, provide an
attractive setting for the development of such models. In particular, they are orders of magnitude more efficient than their
three-dimensional counterparts, thereby permitting all-electron OEP
calculations for elements across the periodic
table.\cite{oepjdtalman,OEP-talman-4,OEP-exchange-15-engel-atoms-molecules,cheng2026atomsfe,trivedi2026spectral}
Moreover, the OEP exchange potential can be determined to high accuracy,
and the static density response function is readily available. This enables the generation of
not only the reference energies and potentials, but also a measure of
the error in the density that arises from the error in the potential,
which is of direct relevance to self-consistent calculations. Although
restricted to isolated atoms, such calculations resolve both the core
and valence shells, and therefore provide a useful platform for
generating high-fidelity data for machine learned models. This provides
the motivation for the present effort.

In this work, we present a machine learned semilocal model for exact
exchange within the OEP framework. In particular, we model the exact
exchange energy at the meta-GGA level, and determine its parameters
using a loss function that includes both the energy and the OEP exchange
potential, with the contribution from the latter defined in terms of the
density response. Considering the PBE0 hybrid
functional\cite{adamo1999toward} as a representative example, we train
the model on all-electron calculations for spherical atoms, wherein the
OEP exchange potentials are verified against an asymptotic analysis that
accounts for nearly degenerate outermost subshells. We find in
self-consistent calculations that the model generally provides an
improvement over the underlying GGA, not only for atoms, but also for
molecules and solids in pseudopotential calculations, without any
retraining. Moreover, we find that the remaining error in the energies
is predominantly functional-driven, rather than density-driven.

The remainder of this manuscript is organized as follows. In
Sec.~\ref{sec:atomic-oep}, we describe the OEP formalism for exact
exchange in atomic structure calculations. In
Sec.~\ref{sec:energy-learning}, we present the machine learned model.
In Sec.~\ref{sec:implementation}, we describe its implementation. In
Sec.~\ref{sec:energy-results}, we assess its accuracy for atoms,
molecules, and solids. Finally, we provide concluding remarks in
Sec.~\ref{sec:conclusions}.

\section{Exact exchange OEP atomic structure formalism} \label{sec:atomic-oep}

We consider a spherical atom with atomic number $Z$. The generalized Kohn--Sham DFT energy functional in radial coordinates can be written as:\cite{CERTIK2024109051, bhowmik2025spectral, cheng2026atomsfe}
\begin{align}
E[\widetilde R_{nl}]=T_s[\widetilde R_{nl}]+E_{xc}[\widetilde R_{nl}]+E_{el}[\rho]\,,\label{Eq:energy}
\end{align}
where $T_s$ is the kinetic energy of non-interacting electrons, $E_{xc}$ is the exchange-correlation energy, and $E_{el}$ is the electrostatic energy. The orbitals are labeled by the principal and azimuthal quantum numbers $n$ and $l$, respectively, with $\widetilde R_{nl}/r$ denoting the radial part of the orbital, $\lambda_{nl}$ the eigenvalue, and $C_lf_{nl}$ the subshell occupation per spin channel. The factor $C_l=2l+1$ arises from spherical symmetry, which requires all states within a subshell to be equally occupied, whereby $f_{nl}\in[0,1]$ is the occupation per state, which is fractional for open subshells. The electron density then takes the form:
\begin{equation}
\rho(r)=\frac{1}{2\pi r^2}\sum_{nl}C_lf_{nl}\,\widetilde R_{nl}^2(r)\,.\label{Eq:density}
\end{equation}

We focus on exchange-correlation functionals that include the exact exchange energy, which in radial coordinates takes the form:\cite{bhowmik2025spectral, cinal, trivedi2026spectral, cheng2026atomsfe}
\begin{align}
& E_X[\widetilde R_{nl}]=-\sum_{nl,\,n'l'}C_lf_{nl}\,C_{l'}f_{n'l'}\sum_{l''}
\begin{pmatrix}l&l'&l''\\0&0&0\end{pmatrix}^{2}\nonumber\\
&\times\iint\widetilde R_{nl}(r)\widetilde R_{n'l'}(r)\,\nu_{l''}(r,r') \widetilde R_{nl}(r')\widetilde R_{n'l'}(r')\,dr\,dr'\,,\label{Eq:Ex}
\end{align}
where $\left(\begin{smallmatrix}l&l'&l''\\0&0&0\end{smallmatrix}\right)$ is the Wigner $3j$ symbol and $\nu_{l''}$ is the radial Coulomb kernel:
\begin{align}
\nu_{l''}(r,r')=\frac{[\min(r,r')]^{l''}}{[\max(r,r')]^{l''+1}}\,.\label{Eq:nu}
\end{align}
The action of the corresponding nonlocal exact exchange operator on the orbitals can be written as:
\begin{align}
& V_X\widetilde R_{nl}(r)=-4C_lf_{nl}\sum_{n'l'}C_{l'}f_{n'l'}\sum_{l''}
\begin{pmatrix}l&l'&l''\\0&0&0\end{pmatrix}^{2}\nonumber\\
&\times\widetilde R_{n'l'}(r)\int\widetilde R_{n'l'}(r')\widetilde R_{nl}(r')\,\nu_{l''}(r,r')\,dr' \,. \label{eq:VX}
\end{align}

In the exact exchange OEP (EXX-OEP) formalism,\cite{OEP-exchange-4-kummel-atoms-molecules, oepjdtalman, engel_dreizler_2011, trivedi2026spectral, cheng2026atomsfe} the nonlocal exact exchange operator is replaced by a local, multiplicative exchange potential $V_X^{\rm OEP}$, determined by the variational problem:\cite{oepjdtalman, trivedi2026spectral, cheng2026atomsfe}
\begin{align}
\min_{V_s}\; E[\widetilde R_{nl}]\quad\mathrm{s.t.}\quad\mathcal{H}_l\widetilde R_{nl}(r)=\lambda_{nl}\widetilde R_{nl}(r)\,,\label{eq:EOEPmin}
\end{align}
where
\begin{align}
\mathcal{H}_l=-\frac12\frac{d^2}{dr^2}+\frac{l(l+1)}{2r^2}+V_s(r)\label{eq:Hl}
\end{align}
is the radial Hamiltonian, with the local potential taking the form:
\begin{align}
V_s(r)=-\frac{Z}{r}+\frac{\widetilde V_H(r)}{r}+V_X^{\rm OEP}(r)+V_c(r)\,.\label{eq:Vs}
\end{align}
Above, $\widetilde V_H/r$ is the Hartree potential and $V_c$ is the correlation potential. The corresponding stationarity condition is the OEP equation:
\begin{align}
\int K_0(r,r';0)\,V_X^{\rm OEP}(r')\,dr'=\Lambda_X(r)\,,\label{eq:OEP}
\end{align}
where
\begin{align}
K_0(r,r';0)&=-4\sum_{nl}C_lf_{nl}\,\widetilde R_{nl}(r)G_{nl}(r,r')\widetilde R_{nl}(r')\,,\nonumber\\
\Lambda_X(r)&=-\sum_{nl}\widetilde R_{nl}(r)\int G_{nl}(r,r')\,V_X\widetilde R_{nl}(r')\,dr'\,,\label{eq:K0Lambda}
\end{align}
with $K_0(r,r';0)$ the static radial density response function and $G_{nl}$ the radial Green's function:
\begin{align}
G_{nl}(r,r')=\sum_{n'\neq n}\frac{\widetilde R_{n'l}(r)\widetilde R_{n'l}(r')}{\lambda_{n'l}-\lambda_{nl}}\,.\label{eq:Green}
\end{align}
Since constants lie in the null space of $K_0$, Eq.~(\ref{eq:OEP}) determines $V_X^{\rm OEP}$ only up to an additive constant.

The direct solution of Eq.~(\ref{eq:OEP}) is numerically ill-conditioned, since both $K_0$ and $\Lambda_X$ decay exponentially away from the nucleus, which can result in spurious oscillations in the potential at large $r$. We therefore adopt the reformulation of K\"ummel and Perdew,\cite{OEP-exchange-4-kummel-atoms-molecules} in which the OEP equation is expressed in terms of orbital shifts, generally yielding a smoother and more accurate potential. In particular, substituting Eq.~(\ref{eq:K0Lambda}) into Eq.~(\ref{eq:OEP}) and collecting terms, we rewrite the OEP equation as:
\begin{align}
\sum_{nl}\widetilde R_{nl}(r)\,\delta\widetilde R_{nl}(r)=0\,,\label{eq:OEPorb}
\end{align}
where
\begin{align}
\delta\widetilde R_{nl}(r)=-\int G_{nl}(r,r')\Big[V_X&-4C_lf_{nl}V_X^{\rm OEP}(r')\Big]\nonumber\\
&\times\widetilde R_{nl}(r')\,dr'\label{eq:dR}
\end{align}
is the orbital shift, which is, up to the factor $4C_lf_{nl}$, the first-order change in $\widetilde R_{nl}$ upon replacing the local exchange potential by the nonlocal exchange operator. Equivalently, $\delta\widetilde R_{nl}$ is the solution of the Sternheimer equation:
\begin{align}
L_{nl}\,\delta\widetilde R_{nl}(r)={}&4C_lf_{nl}\big(V_X^{\rm OEP}(r)+\delta\lambda_{nl}\big)\widetilde R_{nl}(r) -V_X\widetilde R_{nl}(r)\,,\nonumber\\
\mathrm{s.t.}\;&\int\widetilde R_{nl}(r)\,\delta\widetilde R_{nl}(r)\,dr=0\,,\label{eq:Sternheimer}
\end{align}
where $L_{nl}=\mathcal{H}_l-\lambda_{nl}$ and
\begin{align}
\delta\lambda_{nl}=&\frac{1}{4C_lf_{nl}}\int\widetilde R_{nl}(r)\,V_X\widetilde R_{nl}(r)\,dr\nonumber\\
&-\int V_X^{\rm OEP}(r)\,\widetilde R_{nl}^2(r)\,dr\label{eq:dlambda}
\end{align}
is the corresponding first-order change in $\lambda_{nl}$, henceforth referred to as the eigenvalue shift. Notably, Eq.~(\ref{eq:OEPorb}) states that the local potential is optimal when the first-order change in the density upon replacing it by the nonlocal exchange operator vanishes. Though this constrains the sum over subshells, it does not require the individual orbital shifts to vanish.

Multiplying Eq.~(\ref{eq:Sternheimer}) by $\widetilde R_{nl}(r)$, summing over subshells, and using Eqs.~(\ref{Eq:density}) and (\ref{eq:EOEPmin}), we arrive at the representation:\cite{OEP-exchange-4-kummel-atoms-molecules}
\begin{align}
& V_X^{\rm OEP}(r)={}\frac{1}{8\pi r^2\rho(r)}\sum_{nl}\Bigg\{
\widetilde R_{nl}(r)\,V_X\widetilde R_{nl}(r)\nonumber\\
&-4C_lf_{nl}\,\delta\lambda_{nl}\,\widetilde R_{nl}^2(r)
-\frac12\frac{d}{dr}\bigg[\widetilde R_{nl}^2(r)\,
\frac{d}{dr}\bigg(\frac{\delta\widetilde R_{nl}(r)}
{\widetilde R_{nl}(r)}\bigg)\bigg]\Bigg\}\,,
\label{eq:VxKP}
\end{align}
where the first term is the Slater potential, the first two terms together constitute the Krieger--Li--Iafrate (KLI) approximation,\cite{KLI-1} and the third term, which we refer to as the orbital-response term, distinguishes the exact OEP from KLI. In contrast to Eq.~(\ref{eq:OEP}), Eq.~(\ref{eq:VxKP}) expresses the potential at $r$ in terms of the orbitals and orbital shifts at the same $r$, together with the eigenvalue shifts, where the orbital and eigenvalue shifts depend on $V_X^{\rm OEP}$ through Eqs.~(\ref{eq:Sternheimer}) and (\ref{eq:dlambda}), respectively.

The above formulation admits multiple solution strategies, including iterating between the orbital shifts in Eq.~(\ref{eq:Sternheimer}) and the potential in Eq.~(\ref{eq:VxKP}) until self-consistency.\cite{OEP-exchange-4-kummel-atoms-molecules} In this work, we instead adopt a direct approach. In particular, for fixed orbitals, eigenvalues, and occupations, Eqs.~(\ref{eq:Sternheimer}) and (\ref{eq:OEPorb}) constitute a linear system for the orbital shifts, eigenvalue shifts, and the potential, which we solve simultaneously, subject to the orbital shifts vanishing at the origin and the domain boundary. Since these equations are invariant to the addition of a constant to $V_X^{\rm OEP}$ and its subtraction from all $\delta\lambda_{nl}$, we fix this constant by setting $\delta\lambda_h=0$, where $h$ denotes the highest occupied subshell, which corresponds to the potential vanishing as $r\to\infty$.\cite{KLI-1,OEP-exchange-4-kummel-atoms-molecules} We impose this constraint through the Lagrange multiplier $\mu$. Specifically, we arrive at the coupled system:
\begin{widetext}
\begingroup
\setlength{\arraycolsep}{2.5pt}
\newcommand{\blockrowrule}[1]{%
 \noalign{\kern .4pt}\multispan{#1}%
 \xleaders\hbox{\rule{2.3pt}{.3pt}\kern1.7pt}\hfill\cr
 \noalign{\kern .4pt}}
\makeatletter
\newcommand{\blockcolrule}{%
 \hskip\arraycolsep
 \lower\dp\@arstrutbox\vbox to\dimexpr\ht\@arstrutbox+\dp\@arstrutbox\relax{%
   \cleaders\vbox{\hrule width .3pt height 2.3pt\kern1.7pt}\vfill}%
 \hskip\arraycolsep}
\makeatother
\renewcommand{\arraystretch}{1.38}
\newcommand{\gaugerowstrut}{\vphantom{\dfrac{\int}{4C_{l_h}f_h}}}
\begin{equation}
\begin{array}{@{}l@{\;}}
 \vphantom{\vdots}\\ \text{Sternheimer}\\ \vphantom{\vdots}\\ \vphantom{\vdots}\\ \text{Orthogonality}\\ \vphantom{\vdots}\\
 \text{OEP equation}\\ \text{Additive constant}\gaugerowstrut
\end{array}
\left[\begin{array}{@{}ccc@{\blockcolrule}ccc@{\blockcolrule}c@{\blockcolrule}c@{}}
 \ddots & & & \ddots & & & \vdots & \vdots\\
 & L_{nl} & & & -4C_lf_{nl}\widetilde R_{nl} & & -4C_lf_{nl}\widetilde R_{nl} & 0\\
 & & \ddots & & & \ddots & \vdots & \vdots\\ \blockrowrule{8}
 \ddots & & & & & & &\\
 & \widetilde R_{nl} & & & & & &\\
 & & \ddots & & & & &\\ \blockrowrule{8}
 \cdots & -\widetilde R_{nl} & \cdots & 0 & \cdots & 0 & 0 & \widetilde R_h^2\\ \blockrowrule{8}
 0 & \cdots & 0 & 0 & \cdots & 0 & \widetilde R_h^2 & 0\gaugerowstrut
\end{array}\right]
\left[\begin{array}{@{}c@{}}
 \vdots\\ \delta\widetilde R_{nl}\\ \vdots\\ \blockrowrule{1}
 \vdots\\ \delta\lambda_{nl}\\ \vdots\\ \blockrowrule{1}
 V_X^{\rm OEP}\\ \blockrowrule{1}
 \mu\gaugerowstrut
\end{array}\right]
=
\left[\begin{array}{@{}c@{}}
 \vdots\\ -V_X\widetilde R_{nl}\\ \vdots\\ \blockrowrule{1}
 0\\ \vdots\\ 0\\ \blockrowrule{1}
 0\\ \blockrowrule{1}
 \dfrac{\int\widetilde R_h\,V_X\widetilde R_h\,dr}{4C_{l_h}f_h}
\end{array}\right],
\label{eq:sternheimer-block}
\end{equation}
\endgroup
\noindent
where the Sternheimer and orthogonality blocks each contain one equation for every occupied subshell.
\end{widetext}

In the orthogonality rows, $\widetilde R_{nl}$ acts through integration against $\delta\widetilde R_{nl}$, and in the last row, $\widetilde R_h^2$ acts through integration against $V_X^{\rm OEP}$, whereas the entries of the OEP equation row, which corresponds to Eq.~(\ref{eq:OEPorb}), act through pointwise multiplication. The last row fixes the additive constant by imposing $\delta\lambda_h=0$ through Eq.~(\ref{eq:dlambda}), with the multiplier entering the OEP equation row as $\mu\widetilde R_h^2$. Notably, integrating this row, it follows from the orthogonality constraints and the normalization of $\widetilde R_h$ that $\mu=0$, i.e., the constraint does not alter the solution. Upon discretization, the potential, orbital shifts, and eigenvalue shifts are thus obtained in a single linear solve.

Since the density decays exponentially, the numerical determination of the potential becomes increasingly sensitive to errors at large $r$. An analytical characterization of $V_X^{\rm OEP}$ in this region is therefore valuable for verifying the computed potential. We present such an asymptotic analysis in Appendix~\ref{app:asymptotics}, which includes the case of multiple nearly degenerate outermost subshells. In particular, we find that the analytical and computed potentials are in good  agreement, which serves to verify both.


\section{Machine learned model}
\label{sec:energy-learning}

We now present a machine learned model for the exact exchange energy
$E_X$. In particular, we model $E_X$ as a semilocal functional
of the density at the meta-GGA level, i.e., it depends on the density,
its gradient, and its Laplacian, with the corresponding local exchange potential given
by its functional derivative. In what follows, we first describe the
energy functional and the potential, and then the loss function employed
to determine the parameters of the model.

We write the machine learned exchange energy as:
\begin{equation}
 \begin{aligned}
 E_X^{\mathrm{NN}}
 &=\int e_x^{\mathrm{NN}}(\mathbf r)\,d\mathbf r\,,\\
 e_x^{\mathrm{NN}}(\mathbf r)
 &=e_x^{\mathrm{UEG}}\big(\rho(\mathbf r)\big)\,
 F^{\mathrm{NN}}\big(\rho(\mathbf r),s(\mathbf r),q(\mathbf r)\big)\,,
 \end{aligned}
 \label{eq:en-functional}
\end{equation}
where the superscript NN denotes the prediction of the neural network,
$e_x^{\mathrm{NN}}$ is the exchange energy density,
$e_x^{\mathrm{UEG}}(\rho)=-\frac{3}{4}\left(\frac{3}{\pi}\right)^{1/3}\rho^{4/3}$ is the
exchange energy density of the spin-unpolarized uniform electron gas,
and $F^{\mathrm{NN}}$ is the enhancement factor predicted
by the network. In addition, $s$ and $q$ are the reduced gradient and
reduced Laplacian of the density, respectively:
\begin{equation}
 \begin{aligned}
 s(\mathbf r)
 &=\frac{\lvert\nabla\rho(\mathbf r)\rvert}
 {2(3\pi^2)^{1/3}\rho(\mathbf r)^{4/3}}\,,\\
 q(\mathbf r)
 &=\frac{\nabla^2\rho(\mathbf r)}
 {4(3\pi^2)^{2/3}\rho(\mathbf r)^{5/3}}\,.
 \end{aligned}
 \label{eq:en-features}
\end{equation}
Since the density itself is included as a descriptor, the
enhancement factor is not constrained to satisfy the uniform coordinate
scaling relation for exchange. In addition, it is not constrained to
reduce to unity in the limit of the uniform electron gas, i.e., $s=q=0$,
which is not sampled by the atomic data. Instead, these conditions are
satisfied only to the extent that they are learned from the data, as
quantified in the Supplementary Material. Notably, we have found that
excluding the density from the descriptors, i.e., the enhancement factor
depending on $s$ and $q$ alone, whereby the uniform coordinate scaling
relation is satisfied by construction, results in a model with
significantly worse performance.

\begin{figure*}[htbp]
    \centering
    \includegraphics[width=0.9\textwidth]{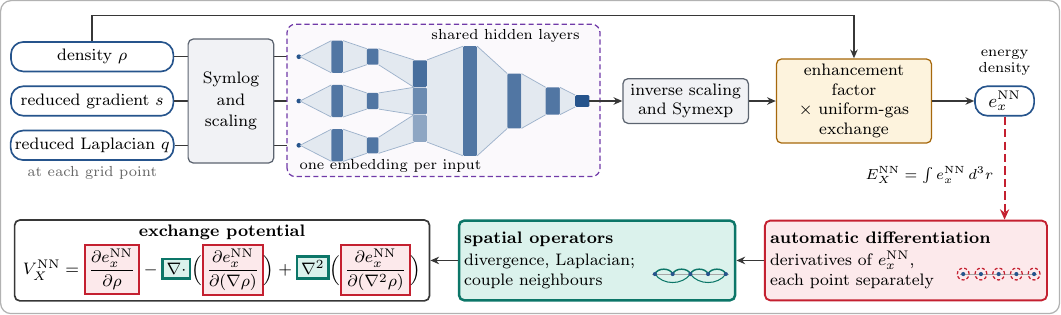}
    \caption{Architecture of the machine learned model. The local descriptors are mapped
    to the exchange energy density $e_x^{\mathrm{NN}}$, with Symlog and
    Symexp denoting the transformations applied to the inputs and the
    output of the network, respectively. AD is used to evaluate the partial
    derivatives of $e_x^{\mathrm{NN}}$, while the divergence and the
    Laplacian in Eq.~(\ref{eq:en-derivative}) are applied explicitly.}
    \label{fig:nn-architecture}
\end{figure*}

In Fig.~\ref{fig:nn-architecture}, we present an outline for the architecture of the
model. In particular, the descriptors $\{\rho,s,q\}$ are transformed by
the symmetric logarithm (Symlog) and standardized before being input to
the network, whose output is then mapped to the enhancement factor by
the symmetric exponential (Symexp), i.e., the inverse of Symlog. These
transformations, which are linear near the origin and logarithmic or
exponential away from it, accommodate the large dynamic range of the
descriptors and the enhancement factor. Additional details of the
network architecture can be found in the Supplementary Material.

The corresponding local exchange potential is given by the functional
derivative of the machine learned exchange energy with respect to the
density:
\begin{equation}
 \begin{aligned}
 V_X^{\mathrm{NN}}(\mathbf r)
 &=\frac{\delta E_X^{\mathrm{NN}}}{\delta\rho(\mathbf r)}\\
 &=\frac{\partial e_x^{\mathrm{NN}}}{\partial\rho}
 -\nabla\cdot\frac{\partial e_x^{\mathrm{NN}}}{\partial(\nabla\rho)}
 +\nabla^2\frac{\partial e_x^{\mathrm{NN}}}{\partial(\nabla^2\rho)}\,,
 \end{aligned}
 \label{eq:en-derivative}
\end{equation}
where the boundary terms arising from the integration by parts have been
assumed to vanish. We evaluate the partial derivatives of
$e_x^{\mathrm{NN}}$ with respect to the density, its gradient, and its
Laplacian using automatic differentiation
(AD),\cite{baydin2018automatic} while applying the divergence and the
Laplacian explicitly through the spatial discretization
(Fig.~\ref{fig:nn-architecture}). Indeed, the direct application of AD
to the discretized energy can, depending on the discretization,
introduce large spurious contributions to the potential at the element
boundaries, as discussed in Appendix~\ref{app:surface_terms}.

The machine learned exchange energy can be used in place of exact
exchange within any hybrid functional. As a representative example, we
consider the PBE0 exchange-correlation
functional:\cite{adamo1999toward}
\begin{equation}
 E_{xc}^{\mathrm{PBE0}}
 =\alpha E_X+(1-\alpha)E_x^{\mathrm{PBE}}+E_c^{\mathrm{PBE}}\,,
 \label{eq:reference-hybrid}
\end{equation}
where $\alpha=0.25$ is the fraction of exact exchange, and
$E_x^{\mathrm{PBE}}$ and $E_c^{\mathrm{PBE}}$ are the PBE exchange and
correlation energies,\cite{PBE} respectively. Replacing the exact
exchange energy with its machine learned counterpart, we arrive at:
\begin{equation}
 E_{xc}^{\mathrm{PBE0,NN}}
 =\alpha E_X^{\mathrm{NN}}
 +(1-\alpha)E_x^{\mathrm{PBE}}+E_c^{\mathrm{PBE}}\,.
 \label{eq:en-hybrid}
\end{equation}
In particular, only the exact exchange contribution is learned, with the
PBE exchange and correlation contributions retained in their original
form. The corresponding exchange-correlation potential is then local:
\begin{equation}
 V_{xc}^{\mathrm{PBE0,NN}}(\mathbf r)
 =\alpha V_X^{\mathrm{NN}}(\mathbf r)
 +(1-\alpha)V_x^{\mathrm{PBE}}(\mathbf r)+V_c^{\mathrm{PBE}}(\mathbf r)\,,
 \label{eq:en-hybrid-potential}
\end{equation}
where $V_x^{\mathrm{PBE}}$ and $V_c^{\mathrm{PBE}}$ are the PBE exchange
and correlation potentials, respectively. The reference
exchange-correlation potential takes the same form:
\begin{equation}
 V_{xc}^{\mathrm{PBE0\text{-}OEP}}(\mathbf r)
 =\alpha V_X^{\mathrm{OEP}}(\mathbf r)
 +(1-\alpha)V_x^{\mathrm{PBE}}(\mathbf r)+V_c^{\mathrm{PBE}}(\mathbf r)\,,
 \label{eq:reference-hybrid-potential}
\end{equation}
where $V_X^{\mathrm{OEP}}$ is the OEP exchange potential, obtained
through the formalism of Sec.~\ref{sec:atomic-oep}, with the exact
exchange energy scaled by $\alpha$ and the PBE terms included in the
local potential.

We determine the parameters of the network using spherical atoms, for
which the exact exchange energy and the OEP exchange potential are
obtained as described in Sec.~\ref{sec:atomic-oep}. The density then
depends only on the radial coordinate, i.e.,
$\rho(\mathbf r)=\rho(r)$, and so do the exchange potentials
$V_X^{\mathrm{NN}}(r)$ and $V_X^{\mathrm{OEP}}(r)$. In particular, we
minimize a loss function that includes both the energy and the
potential, \cite{MLvikram} thereby constraining the functional as well as its
derivative. For a given atom, the loss function takes the
form:
\begin{equation}
 \mathcal{J}=w_E\,\mathcal{L}_E+w_V\,\mathcal{L}_{\eta}\,,
 \label{eq:en-training-objective}
\end{equation}
where $\mathcal{L}_E$ and $\mathcal{L}_{\eta}$ are the contributions
from the energy and the potential, respectively, and $w_E$ and
$w_V$ are the corresponding weights. The loss for the training set is
obtained by averaging over its atoms. The contribution from the
energy is given by:
\begin{equation}
 \mathcal{L}_E=\left|E_X^{\mathrm{NN}}-E_X\right|\,,
 \label{eq:en-energy-loss}
\end{equation}
where $E_X^{\mathrm{NN}}$ is evaluated at the density of the atom, and
$E_X$ is evaluated using its orbitals $\widetilde R_{nl}(r)$. The
contribution from the potential is defined in terms of the density
response:
\begin{equation}
 \begin{aligned}
 \mathcal{L}_{\eta}
 ={}&(1-\eta)\int\left|\int K_0(r,r';0)\,
 \delta V(r')\,dr'\right|dr\\
 &+\eta\int\left[\int\left|K_0(r,r';0)\right|dr\right]
 \left|\delta V(r')\right|dr'\,,
 \end{aligned}
 \label{eq:en-response-loss}
\end{equation}
where $K_0(r,r';0)$ is the static radial density response function in
Eq.~(\ref{eq:K0Lambda}), which provides the response of
$4\pi r^2\rho(r)$ to changes in the potential, $\eta\in[0,1]$ is a
parameter that sets the relative weight of the two terms, and
$\delta V(r)$ is the difference between the machine learned and OEP
exchange potentials at the density of the atom, scaled by the fraction
of exact exchange:
\begin{equation}
 \delta V(r)=\alpha\left[V_X^{\mathrm{NN}}(r)
 -V_X^{\mathrm{OEP}}(r)\right]\,.
 \label{eq:en-potential-residual}
\end{equation}
The first term in Eq.~(\ref{eq:en-response-loss}) measures the change in
the density predicted by the linear response of the atom to
$\delta V(r)$. The second term, which is an upper bound on the first by
the triangle inequality, takes the absolute value prior to the
integration, and therefore prevents the cancellation of positive and
negative differences in the potential. In addition, it constrains constant shifts in the
potential, to which the density response at a fixed number of electrons
is insensitive. Note that since the linear response is employed,
$\mathcal{L}_{\eta}$ represents a first-order estimate for the change in
the density.


\section{Implementation}
\label{sec:implementation}

We now describe the implementation of the machine learned model. In
particular, we discuss the generation of the reference data, the
training of the model, and its evaluation for spherical atoms as well as
three-dimensional systems.

We generate the reference data through all-electron calculations for
neutral atoms and ions with the PBE0 exchange-correlation functional,
wherein the EXX-OEP equations are solved (Sec.~\ref{sec:atomic-oep}),
henceforth referred to as PBE0-OEP. To this end, we employ the spectral
finite-element atomic structure code
SPARC-atomSFE,\cite{cheng2026atomsfe} which uses high-order
$C^0$-continuous Lagrange polynomial basis functions on an exponential
grid, with the nodes in each element distributed according to the
Legendre--Gauss--Lobatto scheme, and Gauss--Legendre quadrature for
numerical integration. The exact exchange energy and the OEP exchange
potential used for training correspond to the PBE0-OEP ground state
density. The dataset spans a broad range of elements, which samples
diverse shell structures and density scales. In addition, it includes
ions, which sample the variation in screening and shell occupations with
the number of electrons, thereby aiding the transferability of the model
to three-dimensional systems. We split the dataset by element, i.e., all
charge states of an element are assigned to the same partition among
training, validation, and testing, which allows the generalization to
elements not seen during training to be assessed.

We implement and train the network in PyTorch
(version~2.10)\cite{paszke2019pytorch} in double precision, with the
training coupled directly to SPARC-atomSFE, which provides the
densities, exact exchange energies, and OEP exchange potentials, as well
as the static density response function appearing in the loss function.
In particular, we transfer these quantities from the finite-element
quadrature points to a common grid using cubic spline interpolation,
where the grid is logarithmically spaced near the nucleus and uniformly
spaced away from it.\cite{trivedi2026spectral} On this grid, we evaluate
the radial integrals in the loss function using the trapezoidal rule,
and the radial derivatives in the machine learned exchange potential
using a cubic spline differentiation matrix with zero-slope conditions
at the endpoints. Indeed, the quantities being differentiated contain
powers of $r$, and so their slopes at the inner boundary are close to
zero, as we have verified numerically. In addition, we exclude the
regions near both endpoints from the fitting of the potential to avoid
numerical instabilities, whereby the imposed slopes have negligible
influence within the retained interval. We perform the training in two
stages, first with $\eta=1$ in Eq.~(\ref{eq:en-response-loss}), i.e.,
supervision of the exchange energies and pointwise potentials, and then
with $\eta=0.05$, i.e., refinement through the inclusion of the density
response, with the second term in Eq.~(\ref{eq:en-response-loss})
retained as a small regularization. Throughout, we employ the Adam
optimizer,\cite{kingma2015adam} and choose the weights in the loss
function to be $w_E=0.1$ and $w_V=1$, based on the performance on the
validation set.

We implement the machine learned model in SPARC-atomSFE for spherical
atoms, and in M-SPARC,\cite{xu2020msparc,zhang2023msparc} a MATLAB
prototype of the SPARC electronic structure
code,\cite{zhang2024sparc,SPARC-3} for three-dimensional systems. In
both cases, we evaluate the partial derivatives of $e_x^{\mathrm{NN}}$
using AD, and apply the spatial derivatives in the potential explicitly
(Appendix~\ref{app:surface_terms}), using the finite-element
discretization of the reference calculations in the former, and
high-order finite differences in the latter. For the three-dimensional
systems, we employ optimized norm-conserving Vanderbilt (ONCV)
pseudopotentials\cite{hamann2013optimized} from the SPMS
set.\cite{shojaei2023soft} In particular, the descriptors, the machine
learned exchange energy, and its potential are evaluated using the
valence density alone, while the nonlinear core correction density, when
present, enters only through the PBE exchange and correlation terms.
This is consistent with the reference, in which the exact exchange
involves the valence orbitals alone. The corresponding PBE0-OEP
calculations are performed using Quantum
ESPRESSO,\cite{Espresso,giannozzi2017advanced} with the same
pseudopotentials. Since the two codes differ in their discretization,
the PBE calculations are performed in both, and the energies, lattice
constants, and bulk moduli reported for the molecules and solids are
measured relative to those for PBE in the same code, while the densities
and gaps are compared directly. Notably, the model trained on
all-electron atoms is applied to pseudopotential calculations for
molecules and solids without any retraining.

\section{Results and discussion}
\label{sec:energy-results}

We now assess the accuracy of the machine learned model, first for
spherical atoms, then for molecules, and finally for solids. The model
is trained on an all-electron dataset comprising 271 neutral atoms and
ions, henceforth collectively referred to as atoms, with the neutral
atoms spanning $Z=1$--$92$ and the ionic charges ranging from $-1$ to
$+8$. The dataset is split by element into 200, 24, and 47 atoms for
training, validation, and testing, respectively.
All calculations are spin unpolarized, and the gaps correspond to the
Kohn--Sham eigenvalues, including for PBE0-OEP. In all cases, we measure
the errors relative to PBE0-OEP, and compare them with those obtained for PBE. Indeed, the aim here is not to assess the
accuracy of the functional relative to experiment or higher levels of
theory, but rather the fidelity with which the machine learned model
reproduces the exact exchange that it replaces. To this end, PBE
provides the natural baseline, since it is recovered when the machine
learned exchange energy is replaced by the PBE exchange energy, whereby
the comparison isolates the approximation made for the exact exchange.
In contrast, meta-GGA functionals also differ from PBE0 in the remaining
exchange and correlation terms, and are not designed to reproduce it,
and so their comparison relative to PBE0-OEP would not be meaningful in
the present context. Additional details of the dataset and the
calculations, as well as the results for the individual systems, can be found in the Supplementary
Material.

\subsection{Atoms}
\label{sec:results-atoms}

\begin{figure}[htbp]
 \centering
 \includegraphics[scale=0.49]{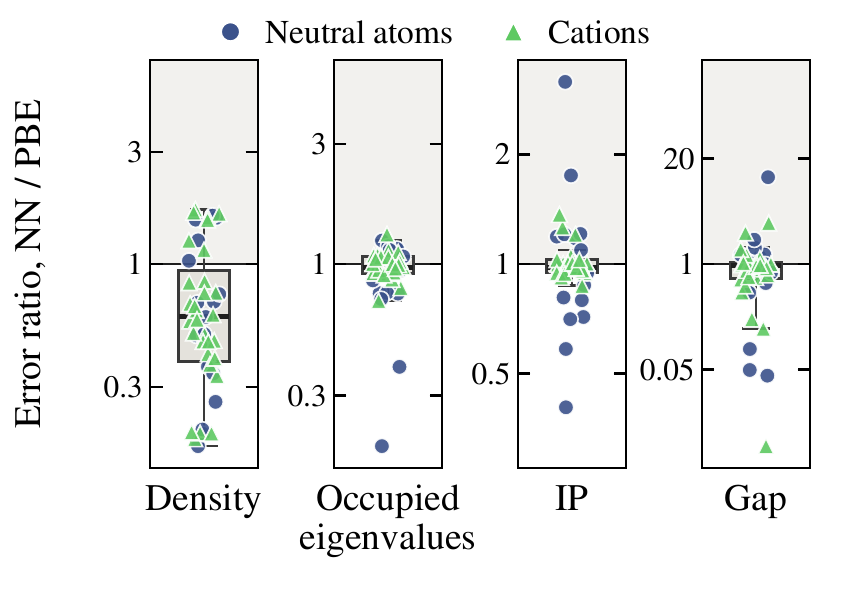}
 \caption{Ratio of the errors for the machine learned model (NN) and PBE
 for the 47 atoms in the
 test set, relative to PBE0-OEP. The error in the density is the relative
 error in the Euclidean norm, while the remaining errors are absolute
 errors.}
 \label{fig:atoms}
\end{figure}

We first consider the 47 atoms in the test set, namely 17 neutral atoms
and 30 cations, none of whose elements are seen during training. In
Table~\ref{tab:en-atomic-validation}, we present the errors in the
density and eigenvalues for the machine learned model and PBE, and in
Fig.~\ref{fig:atoms}, we present the ratio of the two errors for the
individual atoms. We observe that the machine learned model has
lower errors than PBE for all the quantities considered. In particular,
the error in the density is reduced from 0.0084\% to 0.0053\%, i.e., by
36\%. In addition, the error in the gap between the highest occupied and
lowest unoccupied eigenvalues (HOMO--LUMO gap) is reduced from 21.4 to
16.6~mHa, i.e., by 22\%. In contrast, the errors in the occupied
eigenvalues and the ionization potential are reduced only marginally,
from 68.2 to 65.2~mHa and from 62.3 to 60.4~mHa, respectively. We also
observe that the improvement is not uniform across the atoms.
In particular, the error in the density is reduced for the majority of
them, by up to a factor of six, whereas the median ratio for the
ionization potential and the HOMO--LUMO gap is close to one, with the
reduction in the mean error of the gap arising from those for which the
error in PBE is the largest.

\begin{table}[htbp]
 \caption{Errors for the machine learned model (NN) and PBE for the 47
 atoms in the test set, relative to PBE0-OEP. The error in the
 density is the mean relative error in the Euclidean norm, while the
 remaining errors are mean absolute errors. The ionization potential
 (IP) is the negative of the highest occupied eigenvalue.}
 \label{tab:en-atomic-validation}
 \begin{ruledtabular}
 \begin{tabular}{lcc}
 Quantity & NN & PBE\\
 \hline
 Density (\%) & $0.00533$ & $0.00835$ \\
 Occupied eigenvalues (mHa) & $65.17$ & $68.17$ \\
 IP (mHa) & $60.43$ & $62.33$ \\
 HOMO--LUMO gap (mHa) & $16.62$ & $21.40$ \\
 \end{tabular}
 \end{ruledtabular}
\end{table}

\begin{figure}[htbp]
 \centering
 \includegraphics[scale=0.49]{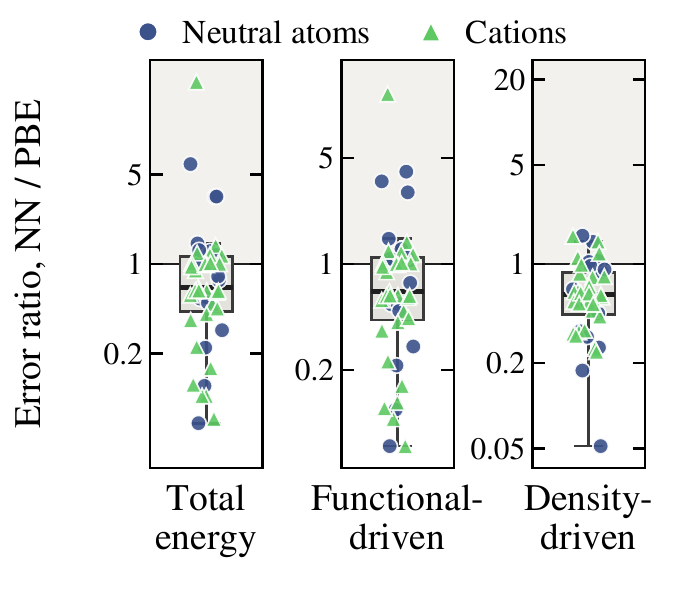}
 \caption{Ratio of the errors in the total energy, along with its
 functional-driven and density-driven components, for the machine learned
 model (NN) and PBE for the 47 atoms in the test set, relative to PBE0-OEP.}
 \label{fig:atoms-decomposition}
\end{figure}

In Table~\ref{tab:en-atomic-decomposition}, we present the error in the
total energy, along with its functional-driven and density-driven
components,\cite{kim2013understanding} and in
Fig.~\ref{fig:atoms-decomposition}, we present the ratio of the errors
for the individual atoms. We observe that the error in the
total energy is reduced from 128.2~mHa for PBE to 68.2~mHa for the
machine learned model, i.e., by nearly a factor of two. Indeed, the
error is dominated by the functional-driven component, which is reduced
from 127.8 to 67.9~mHa, i.e., the approximation of the exchange energy
itself is the main remaining source of error. Notably, the
density-driven error is nearly two orders of magnitude smaller, being
0.9~mHa for the machine learned model and 2.2~mHa for PBE, i.e., it is
reduced by more than a factor of two, which indicates that the
densities from both are of high quality. For the machine learned model,
this can be attributed to the exchange potential being included in the
loss function. Indeed, as shown in the Supplementary Material, when the model is trained on the energy alone,
the self-consistent iteration converges for only 2 of the 17 neutral
atoms in the test set (and for none of the molecules on which it has
been tested). In addition, the refinement
through the density response reduces the error in the total energy for
the neutral atoms in the test set by around 30\%, primarily through the
functional-driven component, while leaving the density-driven error
essentially unchanged. We also observe that the error is reduced for
the majority of the atoms, with the median ratio
for the total energy and its functional-driven component being about
0.65, though the error in the total energy is larger than that for PBE
for a number of them.

\begin{table}[htbp]
 \caption{Mean absolute error in the total energy for the 47 atoms in
 the test set, relative to PBE0-OEP, along with its functional-driven and
 density-driven components.}
 \label{tab:en-atomic-decomposition}
 \begin{ruledtabular}
 \begin{tabular}{lcc}
 Error (mHa) & NN & PBE\\
 \hline
 Total & $68.20$ & $128.16$ \\
 Functional-driven & $67.94$ & $127.81$ \\
 Density-driven & $0.93$ & $2.17$ \\
 \end{tabular}
 \end{ruledtabular}
\end{table}

\subsection{Molecules}
\label{sec:results-molecules}

We next consider 27 molecules at their experimental geometries, namely
$\mathrm{H_2}$, $\mathrm{N_2}$, $\mathrm{F_2}$, $\mathrm{Cl_2}$,
$\mathrm{P_2}$, HF, HCl, LiH, LiF, NaCl, CO, $\mathrm{H_2O}$,
$\mathrm{H_2S}$, $\mathrm{CO_2}$, $\mathrm{SO_2}$, $\mathrm{NH_3}$,
$\mathrm{PH_3}$, $\mathrm{NF_3}$, $\mathrm{BF_3}$, $\mathrm{CH_4}$,
$\mathrm{SiH_4}$, $\mathrm{CF_4}$, $\mathrm{SiF_4}$, $\mathrm{CH_2O}$,
$\mathrm{C_2H_2}$, $\mathrm{C_2H_4}$, and $\mathrm{C_6H_6}$. Notably,
the model trained on all-electron atoms is employed without any
retraining, which tests its transferability to nonspherical densities as
well as to the valence densities of pseudopotential calculations.

\begin{figure}[htbp]
 \centering
 \includegraphics[scale=0.49]{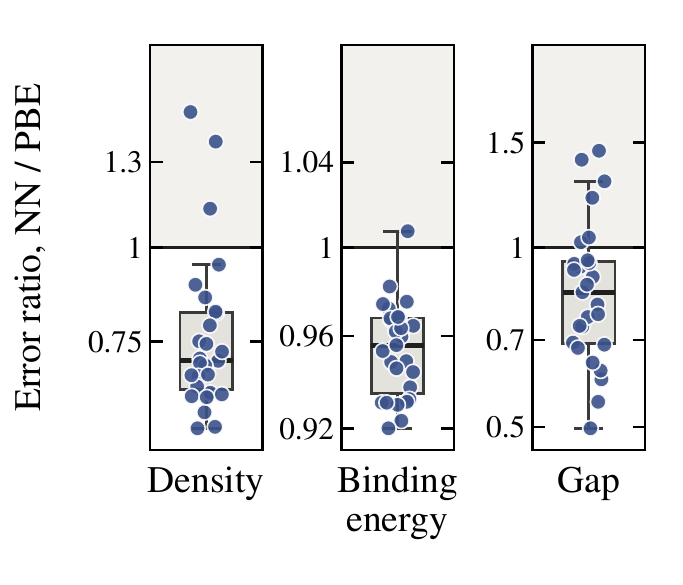}
 \caption{Ratio of the errors for the machine learned model (NN) and PBE
 for the 27 molecules, relative to PBE0-OEP. The error in the density is
 the relative error in the Euclidean norm, while the remaining errors are
 absolute errors. The experimental geometry is used in all cases.}
 \label{fig:molecules}
\end{figure}

In Table~\ref{tab:en-molecules}, we present the errors in the density,
binding energy, and HOMO--LUMO gap of the molecules, and in
Fig.~\ref{fig:molecules}, we present the ratio of the errors for the
individual molecules. We observe that the machine learned model has
lower errors than PBE for all three quantities. In particular, the error
in the density is reduced from 0.98\% to 0.76\%, i.e., by 22\%, with the
machine learned model being more accurate for 24 of the 27 molecules. In
addition, the error in the HOMO--LUMO gap is reduced from 16.8 to
14.8~mHa, i.e., by 12\%, with the machine learned model being more
accurate for 21 of the 27 molecules. Notably, the gap is underestimated
for all the molecules by both the machine learned model and PBE. The
error in the binding energy is also reduced, with the machine learned
model being more accurate for 26 of the 27 molecules, though the
reduction is small, from 51.8 to 49.7~mHa/atom, i.e., by 4\%.

\begin{table}[htbp]
 \caption{Errors for the machine learned model (NN) and PBE for the 27
 molecules, relative to PBE0-OEP. The error in the density is the mean
 relative error in the Euclidean norm, while the remaining errors are
 mean absolute errors. The experimental geometry is used in all
 cases.}
 \label{tab:en-molecules}
 \begin{ruledtabular}
 \begin{tabular}{lcc}
 Quantity & NN & PBE\\
 \hline
 Density (\%) & $0.76$ & $0.98$ \\
 Binding energy (mHa/atom) & $49.66$ & $51.80$ \\
 HOMO--LUMO gap (mHa) & $14.82$ & $16.78$ \\
 \end{tabular}
 \end{ruledtabular}
\end{table}

\begin{figure}[htbp]
 \centering
 \includegraphics[scale=0.49]{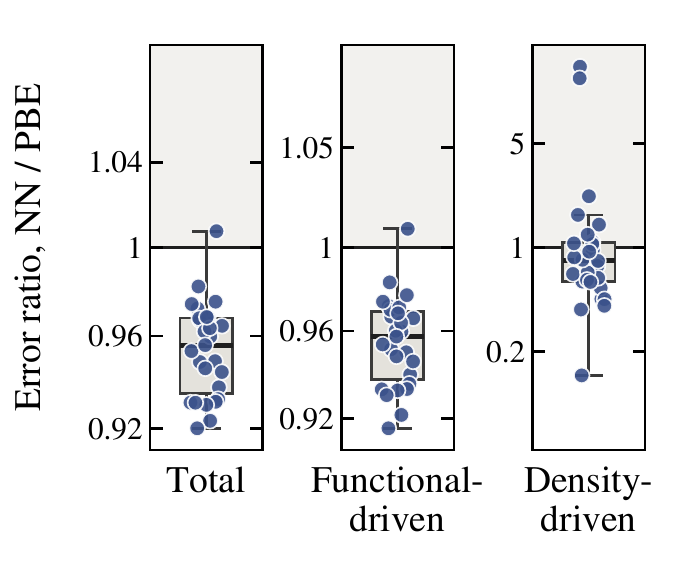}
 \caption{Ratio of the errors in the binding energy, along with its
 functional-driven and density-driven components, for the machine learned
 model (NN) and PBE for the 27 molecules, relative to PBE0-OEP. The
 experimental geometry is used in all cases.}
 \label{fig:molecules-decomposition}
\end{figure}

In Table~\ref{tab:en-molecules-decomposition}, we present the error in
the binding energy of the molecules, along with its functional-driven
and density-driven components, and in
Fig.~\ref{fig:molecules-decomposition}, we present the ratio of the
errors for the individual molecules. Since a common geometry is employed
for the machine learned model, PBE, and PBE0-OEP, the error arises
solely from the functional and the density. In addition, for each
component, the isolated atoms are treated in the same manner as the
molecule, i.e., with the same functional and the orbitals from the same
theory. We observe that the error in the binding energy is almost
entirely functional-driven for both the machine learned model and PBE.
Indeed, the density-driven error is more than two orders of magnitude
smaller, being 0.17 and 0.20~mHa/atom for the machine learned model and
PBE, respectively. This indicates that the densities from both are
sufficiently accurate for the evaluation of the binding energy, i.e.,
the accuracy is limited by the energy functional.

Notably, the error in the binding energy has the same sign for all the
molecules, and is similar for the machine learned model and PBE. Indeed,
it corresponds to the error in the exchange contribution to the binding
energy, which prior to scaling by $\alpha$ is 198.6 and 207.2~mHa/atom
for the machine learned model and PBE, respectively (Supplementary
Material). In particular, this error arises predominantly from the
exchange energy of the isolated atoms, rather than that of the
molecules. This is likely a consequence of the isolated atoms being
spherical and spin unpolarized, whereby they have fractional
occupations, for which the exact exchange energy is more difficult to
reproduce with a semilocal model.\cite{cohen2008fractional}

\begin{table}[htbp]
 \caption{Mean absolute error in the binding energy of the molecules for
 the machine learned model (NN) and PBE, relative to PBE0-OEP, along with
 its functional-driven and density-driven components. The experimental
 geometry is used in all cases.}
 \label{tab:en-molecules-decomposition}
 \begin{ruledtabular}
 \begin{tabular}{lcc}
 Error (mHa/atom) & NN & PBE\\
 \hline
 Total & $49.66$ & $51.80$ \\
 Functional-driven & $49.66$ & $51.76$ \\
 Density-driven & $0.17$ & $0.20$ \\
 \end{tabular}
 \end{ruledtabular}
\end{table}

\subsection{Solids}
\label{sec:results-solids}

We finally consider 24 solids, namely the 12 insulators C, BN, LiH,
LiF, LiCl, NaF, NaCl, KF, KCl, MgO, CaO, and $\mathrm{CaF_2}$, and the
12 semiconductors Si, SiC, BP, BAs, AlP, AlAs, AlSb, GaN, GaP, ZnS,
ZnSe, and CdS, with the model again employed without any retraining.
Note that metals are not considered, since the EXX-OEP implementation in
Quantum ESPRESSO, which is used to generate the reference, does not
support metallic systems.

\begin{figure}[htbp]
 \centering
 \includegraphics[scale=0.49]{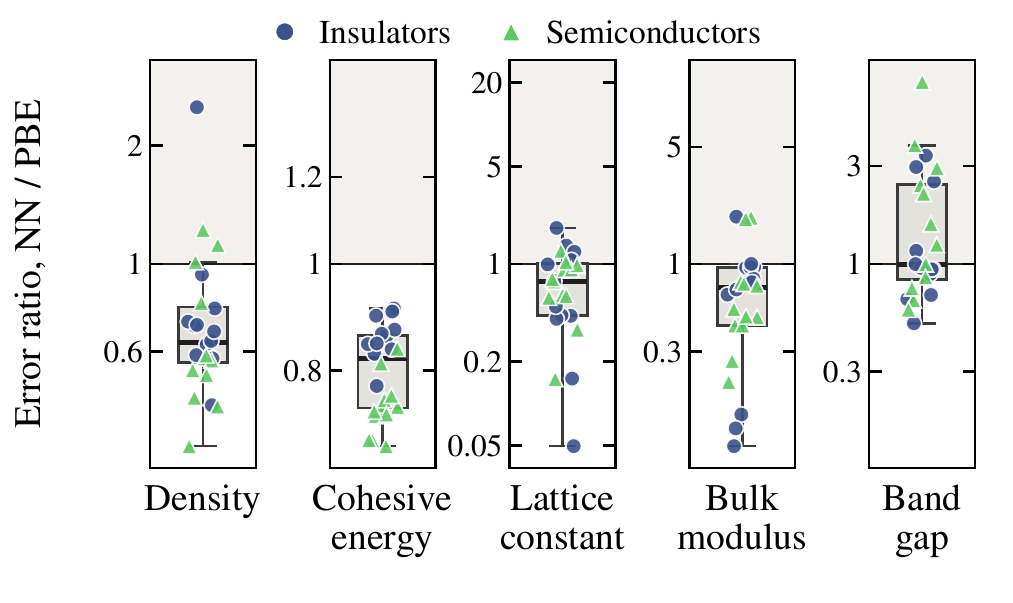}
 \caption{Ratio of the errors for the machine learned model (NN) and PBE
 for the 24 solids, relative to PBE0-OEP. The error in the density is the
 relative error in the Euclidean norm, while the remaining errors are
 absolute errors. The density is evaluated at the experimental lattice
 constant, while the remaining quantities are evaluated at the
 corresponding equilibrium lattice constants.}
 \label{fig:solids}
\end{figure}

In Table~\ref{tab:en-solids}, we present the errors in the density,
cohesive energy, equilibrium lattice constant, bulk modulus, and band
gap of the solids, and in Fig.~\ref{fig:solids}, we present the ratio
of the errors for the individual solids. Here, the density is evaluated
at the experimental lattice constant, while the cohesive energy, bulk
modulus, and band gap are evaluated at the corresponding equilibrium
lattice constants. We observe that the machine learned model has lower
errors than PBE in the density, cohesive energy, lattice constant, and
bulk modulus, for the insulators as well as the semiconductors. In particular, the error in the density is reduced by
30\% and 34\% for the insulators and semiconductors, respectively, with
the machine learned model being more accurate for 20 of the 24 solids.
Notably, the error in the cohesive energy is reduced for every solid,
by 13\% for the insulators and 25\% for the semiconductors. Moreover,
the error in the lattice constant is reduced from 0.038 to 0.023~\AA\
for the insulators and from 0.059 to 0.046~\AA\ for the semiconductors,
and the error in the bulk modulus is reduced by 25\% and 23\%,
respectively. In contrast, the error in the band gap is not reduced by
the machine learned model. In particular, it
is comparable to that of PBE for the insulators, i.e., 19.4 and
19.1~mHa, respectively, and larger for the semiconductors, i.e., 10.1
and 8.5~mHa, respectively, with the ratio of the errors varying
considerably across the solids. This is unlike the atoms and molecules,
wherein the error in the gap is reduced. Notably, the errors in the band
gap for the machine learned model and PBE are strongly correlated across
the solids, with a Spearman coefficient of 0.82, whereas they are not
correlated with the fraction of electrons outside the range of the
training data (Supplementary Material). Therefore, the error in the band
gap does not appear to arise from environments that are not represented
in the training data.

\begin{table}[htbp]
 \small
 \setlength{\tabcolsep}{2pt}
 \caption{Errors for the machine learned model (NN) and PBE for the 24
 solids, relative to PBE0-OEP. The error in the density is the mean
 relative error in the Euclidean norm, while the remaining errors are
 mean absolute errors. The density is evaluated at the experimental
 lattice constant, while the remaining quantities are evaluated at the
 corresponding equilibrium lattice constants.}
 \label{tab:en-solids}
 \begin{ruledtabular}
 \begin{tabular}{lcccc}
 & \multicolumn{2}{c}{Insulators} & \multicolumn{2}{c}{Semiconductors}\\
 \cline{2-3}\cline{4-5}
 Quantity & NN & PBE & NN & PBE\\
 \hline
 Density (\%) & $0.52$ & $0.74$ & $0.91$ & $1.38$ \\
 Cohesive energy (mHa/atom) & $37.37$ & $43.00$ & $35.79$ & $47.74$ \\
 Lattice constant (\AA) & $0.023$ & $0.038$ & $0.046$ & $0.059$ \\
 Bulk modulus (GPa) & $7.1$ & $9.5$ & $10.6$ & $13.8$ \\
 Band gap (mHa) & $19.35$ & $19.12$ & $10.10$ & $8.48$ \\
 \end{tabular}
 \end{ruledtabular}
\end{table}

\begin{figure}[htbp]
 \centering
 \includegraphics[scale=0.49]{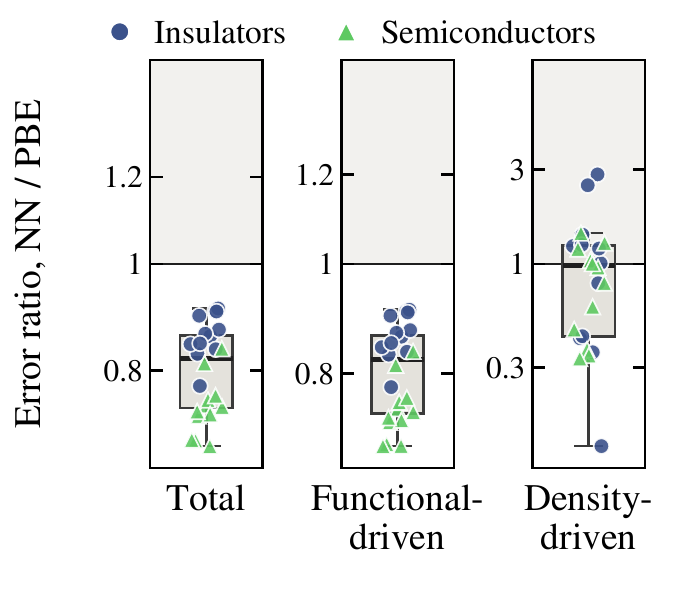}
 \caption{Ratio of the errors in the cohesive energy, along with its
 functional-driven and density-driven components, for the machine learned
 model (NN) and PBE for the 24 solids, relative to PBE0-OEP. The
 experimental lattice constant is used in all cases.}
 \label{fig:solids-decomposition}
\end{figure}

In Table~\ref{tab:en-solids-decomposition}, we present the error in the
cohesive energy of the solids, along with its functional-driven and
density-driven components, and in Fig.~\ref{fig:solids-decomposition},
we present the ratio of the errors for the individual solids. Here, the
experimental lattice constant is employed for the machine learned model,
PBE, and PBE0-OEP, whereby the error arises solely from the functional
and the density. In addition, as for the molecules, the isolated atoms
are treated in the same manner as the solid for each component. We
observe that the error in the cohesive energy is again almost entirely
functional-driven, with the density-driven error being more than two
orders of magnitude smaller for both the machine learned model and PBE.
Consequently, the reduction in the error in the cohesive energy for the
machine learned model arises from the functional-driven component, which
is reduced for every solid. Indeed, as for the molecules, the error in the cohesive energy
corresponds to the error in its exchange contribution, which is smaller
for the machine learned model for every solid (Supplementary Material).
For the insulators, this error again arises predominantly from the
exchange energy of the isolated atoms, rather than that of the solids.

\begin{table}[htbp]
 \caption{Mean absolute error in the cohesive energy of the 24 solids for
 the machine learned model (NN) and PBE, relative to PBE0-OEP, along with
 its functional-driven and density-driven components. The experimental
 lattice constant is used in all cases.}
 \label{tab:en-solids-decomposition}
 \begin{ruledtabular}
 \begin{tabular}{lcccc}
 & \multicolumn{2}{c}{Insulators} & \multicolumn{2}{c}{Semiconductors}\\
 \cline{2-3}\cline{4-5}
 Error (mHa/atom) & NN & PBE & NN & PBE\\
 \hline
 Total & $37.39$ & $43.05$ & $35.87$ & $47.90$ \\
 Functional-driven & $37.51$ & $43.06$ & $36.09$ & $48.15$ \\
 Density-driven & $0.20$ & $0.20$ & $0.31$ & $0.38$ \\
 \end{tabular}
 \end{ruledtabular}
\end{table}

We cannot provide a direct comparison of the timings for the machine
learned model and PBE0-OEP, since the EXX-OEP method is not available in
M-SPARC. Instead, we compare each with PBE in the same code. In
particular, the PBE0-OEP calculations for the solids in Quantum ESPRESSO
take more than two orders of magnitude longer than the corresponding PBE
calculations, whereas a self-consistent iteration with the machine
learned model in M-SPARC takes around 1.15 times as long as that with
PBE, i.e., the cost of the machine learned model is essentially that of
a semilocal functional.

Overall, the above results demonstrate that a model trained solely on
all-electron spherical atoms transfers to pseudopotential calculations
for molecules and solids without any retraining. In particular, the
machine learned model generally provides an improvement over PBE, not
only for atoms, but also for molecules and solids, the exception being
the band gaps of the solids. Moreover, the remaining error in the
energies is predominantly functional-driven.

\section{Concluding remarks}
\label{sec:conclusions}

In this work, we have presented a machine learned semilocal model for
exact exchange within the OEP framework. In particular, we have modeled
the exact exchange energy at the meta-GGA level, through an enhancement
factor that depends on the density, its reduced gradient, and its
reduced Laplacian. The parameters of the model have been determined
using a loss function that includes both the energy and the OEP exchange
potential, with the contribution from the latter defined in terms of the
density response. Considering PBE0 as a representative example, we have
trained the model on all-electron calculations for spherical atoms,
wherein the OEP exchange potentials have been verified against an
asymptotic analysis that accounts for nearly degenerate outermost
subshells. In self-consistent calculations, we have found that the model
generally provides an improvement over PBE, not only for atoms not seen
during training, but also for molecules and solids in pseudopotential
calculations, without any retraining. In particular, the densities,
energies, and equilibrium properties are improved, as are the gaps of
atoms and molecules, though not those of solids. Moreover, we have found
the remaining error in the energies to be predominantly
functional-driven rather than density-driven. Overall, this work
represents a step toward an accurate and efficient alternative to exact
exchange within the OEP framework for electronic structure calculations.

Extending the training data to include pseudopotential calculations for
molecules and solids is likely to further improve the accuracy for such
systems, making it a worthy subject for future research. So too are the extension of the model to
spin-polarized systems, and the inclusion of additional descriptors as
well as exact conditions to further reduce the error in the energy
functional. In addition, the framework is restricted neither to PBE0 nor
to exact exchange. In particular, its extension to other hybrid
functionals, including those that are range-separated, and to
correlation within the RPA, where the cost of the OEP is substantially
larger, are promising directions to pursue.


\section*{Supplementary Material}
See the Supplementary Material for the complete derivation of the
asymptotic behavior of the OEP exchange potential and its numerical
tests, additional details of the network architecture, the dataset, and
the three-dimensional calculations, the analysis of the exact
conditions, the loss function, and the descriptor coverage, the results
for the individual atoms, molecules, and solids, and a description of
the accompanying data and model.


\begin{acknowledgments}
The authors gratefully acknowledge the support of the U.S. Department of Energy, Office of Science under grant DE-SC0023445.
\end{acknowledgments}


\section*{Author Declarations}
The authors have no conflicts to disclose.


\section*{Data Availability Statement}
The data that support the findings of this study are available
within the article and its Supplementary Material.


\appendix

\section{Asymptotics of the atomic OEP exchange potential}\label{app:asymptotics}

We now analyze the asymptotic behavior of the OEP exchange potential $V_X^{\rm OEP}$, i.e., its behavior far from the nucleus. The well-known result for the decay of the potential is determined by the highest occupied subshell alone. However, as shown below, for atoms with nearly degenerate outermost subshells, this result can be attained only at distances of tens to hundreds of bohr from the nucleus, where the density is too small to be resolved numerically. We therefore consider the general case in which the density far from the nucleus is carried by a set $\mathcal F$ of outermost subshells, henceforth referred to as the competing subshells, with the contributions of all other subshells being exponentially smaller. Below, we outline the main steps of the analysis, with the complete derivation provided in the Supplementary Material.

For any subshell quantity $X_{nl}$, we introduce the density-weighted average:
\begin{align}
\overline X(r)=\frac{1}{2\pi r^2\rho(r)}\sum_{nl\in\mathcal F}C_lf_{nl}\widetilde R_{nl}^2(r)\,X_{nl}\,,\label{eq:avg}
\end{align}
which depends on $r$ through the density fractions $C_lf_{nl}\widetilde R_{nl}^2(r)/(2\pi r^2\rho(r))$. At large $r$, the nonlocal exact exchange operator acts on each competing subshell as:
\begin{align}
V_X\widetilde R_{nl}(r)\to-\frac{4C_lf_{nl}^2}{r}\,\widetilde R_{nl}(r)\,,\label{eq:VXasym}
\end{align}
whereby the Slater term in Eq.~(\ref{eq:VxKP}) tends to $-\overline f(r)/r$, while the second term equals $-\overline{\delta\lambda}(r)$ by definition. For the orbital-response term, inserting the limiting forms of the terms on the right-hand side of the Sternheimer equation in Eq.~(\ref{eq:Sternheimer}), we obtain the relative orbital shifts:
\begin{align}
\frac{\delta\widetilde R_{nl}(r)}{\widetilde R_{nl}(r)}=\frac{4C_lf_{nl}\,\big[\delta\lambda_{nl}-\overline{\delta\lambda}(r)\big]}{\sqrt{-2\lambda_h}}\;r+O(\log r)\,.\label{eq:q}
\end{align}
Notably, the relative orbital shifts grow linearly in $r$, with either sign, whenever the eigenvalue shifts of the competing subshells differ, which is the central feature of the competing-subshell regime. Indeed, the OEP equation in Eq.~(\ref{eq:OEPorb}) requires the sum of the orbital shifts over subshells to vanish, but not the individual shifts. Substituting Eq.~(\ref{eq:q}) into the orbital-response term of Eq.~(\ref{eq:VxKP}), and using Eq.~(\ref{eq:OEPorb}), we arrive at:
\begin{align}
V_X^{\rm OEP}(r)=-\frac{\overline f(r)}{r}-\overline{\delta\lambda}(r)-r\,\frac{d\overline{\delta\lambda}(r)}{dr}+O\!\Big(\frac{\log r}{r^2}\Big)\,,\label{eq:compact}
\end{align}
where the third term is the contribution of the orbital response. This result holds for any number of competing subshells.

To make Eq.~(\ref{eq:compact}) explicit, we evaluate $d\overline{\delta\lambda}(r)/dr$ using the asymptotic form of the orbitals, whereby the density fraction of a subshell increases with $r$ if its eigenvalue is above the density-weighted average, and decreases if its angular momentum is above the density-weighted average. In particular, we arrive at:
\begin{align}
V_X^{\rm OEP}(r)=&-\frac{\overline f(r)}{r}-\overline{\delta\lambda}(r)
+\frac{1}{\sqrt{-2\lambda_h}\;r}\,\frac{1}{2\pi r^2\rho(r)}\nonumber\\
&\times\sum_{nl\in\mathcal F}C_lf_{nl}\widetilde R_{nl}^2(r)\,\Big\{\big[\,l(l+1)-\overline{l(l+1)}(r)\,\big]\nonumber\\
&\qquad+2r^2\big[\overline\lambda(r)-\lambda_{nl}\big]\Big\}\big[\delta\lambda_{nl}-\overline{\delta\lambda}(r)\big]\nonumber\\
&+O\!\Big(\frac{\log r}{r^2}\Big)\,,\label{eq:result}
\end{align}
which is applicable for radii satisfying:
\begin{align}
r^2\big[\overline\lambda(r)-\lambda_{nl}\big]=O(1)\qquad\forall\,nl\in\mathcal F\,,\label{eq:window}
\end{align}
henceforth referred to as the competing-subshell window. Within this window, the last term in Eq.~(\ref{eq:result}) is $O(1/r)$, i.e., of the same order as the monopole term $-\overline f(r)/r$. It depends on the eigenvalue shifts only through their differences, consistent with $V_X^{\rm OEP}$ being defined up to a constant.

We now discuss the consequences of Eq.~(\ref{eq:result}). First, when a single subshell carries the density, $\mathcal F=\{h\}$ and every average reduces to its value for $h$, whereby the last term vanishes and we recover the well-known result:\cite{KLI-1,OEP-exchange-5-kummel-atoms-molecules,lehtolafem4}
\begin{align}
V_X^{\rm OEP}(r)\to-\frac{f_h}{r}-\delta\lambda_h\,.\label{eq:standard}
\end{align}
This is consistent with the choice $\delta\lambda_h=0$ in the main text, for which the potential vanishes as $r\to\infty$. However, since the density of subshell $nl$ relative to that of the highest occupied subshell decays exponentially at a rate set by the eigenvalue gap $\lambda_h-\lambda_{nl}$, the lower subshells drop out of $\mathcal F$ only for:
\begin{align}
r\gg\frac{\sqrt{-2\lambda_h}}{2(\lambda_h-\lambda_{nl})}\,.\label{eq:crossover}
\end{align}
For the $s$--$d$ and $d$--$f$ eigenvalue gaps of a few millihartree or smaller that occur in some transition-metal and lanthanide atoms, this radius can be tens to hundreds of bohr, where the density is too small to be resolved numerically. Second, the KLI approximation, which consists of the first two terms of Eq.~(\ref{eq:VxKP}), corresponds to $-\overline f(r)/r-\overline{\delta\lambda}(r)$, and therefore differs from the exact OEP by the orbital-response term $-r\,d\overline{\delta\lambda}(r)/dr$. Within the competing-subshell window, this term is $O(1/r)$, whereby KLI is in error at the same order as the monopole term.

\begin{figure}[htbp]
 \centering
 \includegraphics[width=0.93\linewidth]{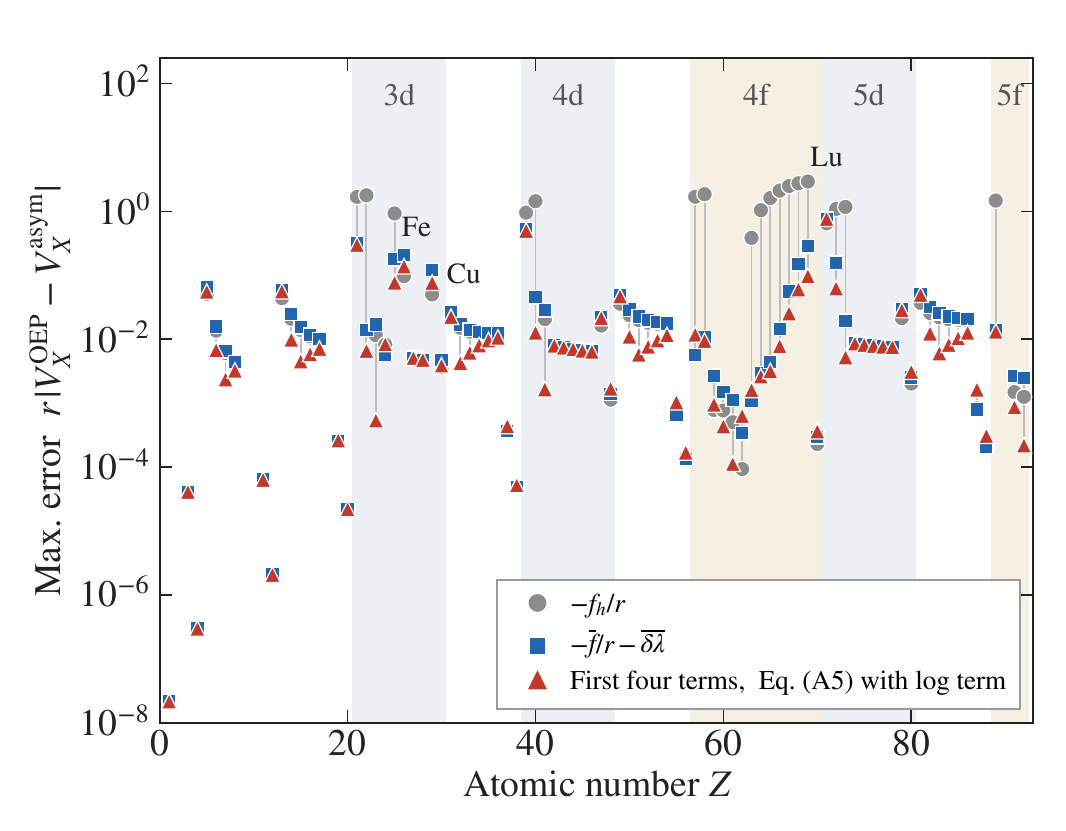}
 \caption{Verification of the computed OEP exchange potential against the asymptotic analysis, in terms of the maximum error over $r\in[12,16]$ bohr. The vertical lines connect the results for each atom.}
 \label{fig:asymptotic-verification}
\end{figure}

In Fig.~\ref{fig:asymptotic-verification}, we verify the above analysis against the computed potential. In particular, we present the maximum error in $r\,V_X^{\rm OEP}(r)$ over $r\in[12,16]$ bohr for the single-subshell result in Eq.~(\ref{eq:standard}), the first two terms of Eq.~(\ref{eq:result}), and Eq.~(\ref{eq:result}) with the leading logarithmic correction, which is derived in the Supplementary Material. For atoms with a single outermost subshell, the three results nearly coincide and are in agreement with the computed potential, with errors below $10^{-1}$. For atoms with competing subshells, which occur in the $d$ and $f$ blocks, we observe that the single-subshell result has errors up to order unity, i.e., it fails at the order of the monopole term itself. In contrast, accounting for the competing subshells reduces the error by up to three orders of magnitude, with the orbital-response term and the logarithmic correction providing a further reduction in most cases. Overall, the agreement between the analytical and computed potentials serves to verify both.

In summary, for atoms with nearly degenerate outermost subshells, it is Eq.~(\ref{eq:result}) rather than Eq.~(\ref{eq:standard}) that describes the decay of $V_X^{\rm OEP}$ at distances where the density can be resolved numerically, with the monopole term set by the density-weighted occupation $\overline f(r)$ rather than $f_h$, and the orbital-response term being of the same order, as confirmed by the comparison with the computed potential.


\section{Element boundary contributions in automatic differentiation}
\label{app:surface_terms}

We now discuss the element boundary contributions that can arise when
the potential is obtained from the discretized energy through automatic differentiation (AD), and
the conditions under which they appear. To this end, consider an
energy of a spherical density of the form:
\begin{equation}
\mathcal{E}=4\pi\int e\big(\rho(r),\rho'(r),\rho''(r)\big)\,r^2dr\,,
\label{app:st_energy}
\end{equation}
where $e$ is the energy density, and $\rho'(r)$ and $\rho''(r)$ are the
first and second radial derivatives of the density, respectively. Let
the radial domain be divided into elements with interior element
boundaries $r_K$, where $r_K^-$ and $r_K^+$ denote the sides of the
element boundary belonging to elements $K$ and $K+1$, respectively.
Taking the variation of Eq.~(\ref{app:st_energy}), integrating by parts
within each element, once for the term in $\rho'(r)$ and twice for the
term in $\rho''(r)$, and summing over the elements, we obtain:
\begin{equation}
\begin{aligned}
\delta\mathcal{E}={}&4\pi\int V(r)\,\delta\rho(r)\,r^2dr\\
&+4\pi\sum_{K}r_K^2\Big[
f(r_K^-)\,\delta\rho(r_K^-)-f(r_K^+)\,\delta\rho(r_K^+)\\
&\qquad+g(r_K^-)\,\delta\rho'(r_K^-)
-g(r_K^+)\,\delta\rho'(r_K^+)\Big]\,,
\end{aligned}
\label{app:st_faces}
\end{equation}
where
\begin{equation}
V(r)=\frac{\partial e}{\partial\rho}
-\frac{1}{r^2}\frac{d}{dr}
\left(r^2\frac{\partial e}{\partial\rho'}\right)
+\frac{1}{r^2}\frac{d^2}{dr^2}
\left(r^2\frac{\partial e}{\partial\rho''}\right)\,,
\label{app:st_V}
\end{equation}
\begin{equation}
f(r)=\frac{\partial e}{\partial\rho'}
-\frac{1}{r^2}\frac{d}{dr}
\left(r^2\frac{\partial e}{\partial\rho''}\right)\,,
\quad
g(r)=\frac{\partial e}{\partial\rho''}\,.
\label{app:st_fg}
\end{equation}
Here, the contributions at the origin and the outer boundary vanish, the
latter for a sufficiently large domain. When the variations
$\delta\rho(r)$ and $\delta\rho'(r)$ are continuous across the element
boundaries, their values on the two sides of each element boundary
coincide, whereby Eq.~(\ref{app:st_faces}) becomes:
\begin{equation}
\begin{aligned}
\delta\mathcal{E}={}&4\pi\int V(r)\,\delta\rho(r)\,r^2dr\\
&+4\pi\sum_{K}r_K^2\Big\{
\big[f(r_K^-)-f(r_K^+)\big]\delta\rho(r_K)\\
&\qquad+\big[g(r_K^-)-g(r_K^+)\big]\delta\rho'(r_K)\Big\}\,.
\end{aligned}
\label{app:st_jump}
\end{equation}
For a smooth density, $f(r)$ and $g(r)$ are continuous, and so the sum
vanishes, i.e., the potential is $V(r)$.

\begin{figure}[htbp]
\centering
\includegraphics[width=0.93\linewidth]{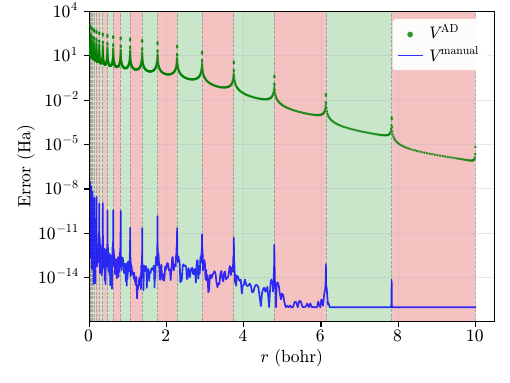}
\caption{Error in the PBE exchange potential obtained from AD of the
discretized energy ($V^{\rm AD}$), and from AD for the partial
derivatives of the energy density with the spatial derivatives applied
explicitly ($V^{\rm manual}$), relative to the analytical potential
($V$), for the electron density of the hydrogen atom. The dashed lines
denote the element boundaries.}
\label{app:fig_potential_comparison}
\end{figure}

In the discretized energy, the integral over each element is evaluated
by quadrature, with the density represented by its values at the
quadrature points and its derivatives obtained from the corresponding
interpolating polynomial. Therefore, within each element, the variation
of the density takes the form:
\begin{equation}
\delta\rho(r)=\sum_{q}\delta\rho(r_q)\,\phi_q(r)\,,
\label{app:st_interp}
\end{equation}
where $r_q$ are the quadrature points of the element and $\phi_q(r)$ are
the associated Lagrange polynomials. AD differentiates with respect to
the values of the density at the quadrature points, which are
independent in each element. In SPARC-atomSFE, we employ Gauss--Legendre
quadrature, which is chosen for the all-electron calculations because of
the singularity at $r=0$, which precludes a quadrature point at the
origin, i.e., the boundary of the first element. The quadrature points
are then interior to the elements, whereby the variations on the two sides of an element boundary
are independent, and all four terms in Eq.~(\ref{app:st_faces}) are
retained. Indeed, substituting
Eq.~(\ref{app:st_interp}) into Eq.~(\ref{app:st_faces}), we obtain for a
quadrature point $r_q$ in element $K$, to within the error in the
quadrature:
\begin{equation}
\begin{aligned}
&V^{\mathrm{AD}}(r_q)=V(r_q)\\
&\;+\frac{r_K^2}{\omega_q r_q^2}\Big[f(r_K^-)\,\phi_q(r_K)
+g(r_K^-)\,\phi_q'(r_K)\Big]\\
&\;-\frac{r_{K-1}^2}{\omega_q r_q^2}\Big[f(r_{K-1}^+)\,\phi_q(r_{K-1})
+g(r_{K-1}^+)\,\phi_q'(r_{K-1})\Big]\,,
\end{aligned}
\label{app:st_autograd}
\end{equation}
where $\omega_q$ is the quadrature weight, and $r_{K-1}$ and $r_K$ are
the boundaries of the element. The boundary contributions in
Eq.~(\ref{app:st_autograd}), which are the discrete counterparts of
Dirac delta functions and their derivatives located at the element
boundaries, integrate to zero over the domain. However, they are large
pointwise. Indeed, they are inversely proportional to the quadrature
weights, and are present at all the quadrature points of the element,
whereby they can exceed $V(r)$ itself by orders of magnitude, as
demonstrated in Fig.~\ref{app:fig_potential_comparison}. It is therefore
essential that they be avoided when the potential is required pointwise,
e.g., by using AD only for the partial derivatives of $e$ and applying
the spatial derivatives in Eq.~(\ref{app:st_V}) explicitly, as done in
this work.

The above boundary contributions do not appear in the following cases.
First, when the energy density depends on the density alone, i.e.,
$e=e(\rho(r))$, we have $f(r)=g(r)=0$, and so
$V^{\mathrm{AD}}(r)=V(r)$ for any choice of elements and quadrature.
Second, when the quadrature points include the element boundaries and
are shared between adjacent elements, e.g., in Gauss--Lobatto
quadrature, the density there is a single variable, i.e.,
$\delta\rho(r_K^-)=\delta\rho(r_K^+)$, whereby the terms in $f$ from
the two elements cancel, as in Eq.~(\ref{app:st_jump}). In
particular, for an energy density that depends on $\rho(r)$ and
$\rho'(r)$ alone, this is sufficient for $V^{\mathrm{AD}}(r)=V(r)$. The
terms in $g$, which are present only when the energy density depends on
$\rho''(r)$, cancel in the same manner only when $\delta\rho'(r)$ is
also continuous across the element boundaries.

The above analysis carries over to three dimensions, with the element
boundaries now being surfaces and $\delta\rho'$ replaced by the normal
derivative of $\delta\rho$. In particular, for finite-element
discretizations in which the quadrature points are interior to the
elements, both sets of terms appear. When the quadrature points on the
element boundaries are instead shared between adjacent elements, the
terms in $\delta\rho$ do not appear, while those in its normal
derivative remain unless the normal derivative is also continuous across
the element boundaries. Neither set of terms arises in planewave
discretizations, or in finite-difference discretizations on uniform
grids with central stencils and periodic/zero Dirichlet boundary
conditions, wherein integration by parts holds exactly on the grid.


\section*{References \vspace{-5mm}}

%


\end{document}